\documentclass[final,5p,times,twocolumn,nopreprintline]{elsarticle}
\journal{Optics Communications}

\usepackage[T1]{fontenc}

\usepackage{amsmath}
\usepackage{amssymb}
\usepackage{bm}
\usepackage[stretch=25,shrink=25]{microtype}
\usepackage{placeins}
\usepackage{booktabs}
\usepackage{tabularx}
\usepackage[hidelinks]{hyperref}
\biboptions{sort&compress}


\newcommand{\ii}{\mathrm{i}}
\newcommand{\dd}{\mathrm{d}}

\ifdefined\pdfinfoomitdate\pdfinfoomitdate=1\fi
\ifdefined\pdftrailerid\pdftrailerid{}\fi
\ifdefined\pdfsuppressptexinfo\pdfsuppressptexinfo=15\fi

\makeatletter
\AddToHook{begindocument/end}{\let\Hy@title\@empty\let\Hy@author\@empty}
\makeatother

\begin{document}
\hypersetup{pdftitle={},pdfauthor={},pdfcreator={},pdfproducer={}}
\raggedbottom
\widowpenalty=10000
\clubpenalty=10000
\displaywidowpenalty=10000

\begin{frontmatter}
\title{Phase transfer and interference in degenerate four-wave mixing with Laguerre--Gaussian pump beams}

\author[1]{Alexandre A. C. de Almeida}
\author[1]{Pedro H. Ferreira}
\author[1]{Mateus R. L. da Motta}
\author[2]{Marco P. M. de Souza}
\author[1]{Sandra S. Vianna\corref{cor1}}
\ead{sandra.vianna@ufpe.br}
\cortext[cor1]{Corresponding author.}
\address[1]{Departamento de Física, Universidade Federal de Pernambuco, 50670-901 Recife, Pernambuco, Brazil}
\address[2]{Universidade Federal de Rondônia, Campus Ji-Paraná, 76900-726 Ji-Paraná, Rondônia, Brazil}

\begin{abstract}
We study how a spatially uniform phase applied to one of two Laguerre--Gaussian pump beams is transferred to the fields generated by degenerate four-wave mixing in rubidium vapor. Both pump beams originate from a single laser and establish a common phase reference for the two nonlinear signals. By superimposing the generated fields coaxially, we observe a petal-shaped interference pattern that rotates as we scan the phase of one pump. We examine this rotation for different input topological charges and matched or unequal output paths. In both configurations, we calculate the circular cross-correlation of angular intensity profiles from consecutive images to extract the rotation angle, from which we infer the change in relative phase between the generated fields. A paraxial model reproduces the observed rotation and curvature of the fringes. Even with unequal output paths, the fringe rotation allows us to detect a change in the relative phase of the pumps using only the light generated by the mixing process.
\end{abstract}
\end{frontmatter}

\section{Introduction}
Laguerre--Gaussian (LG) modes are widely used in structured-light experiments for their well-defined spatial phase and orbital angular momentum (OAM)~\cite{Forbes2021}. Their helical phase factor $\mathrm{e}^{\ii\ell\varphi}$ defines the topological charge $\ell$ and gives an OAM of $\ell\hbar$ per photon along the propagation direction~\cite{Allen1992,YaoPadgett2011}. When two vortex fields of different charges are superimposed coaxially, their interference forms petal or spiral patterns~\cite{Vickers2008,Dong2024}. The charge difference sets the number of petals, while the relative optical phase sets their orientation at a given radius. In particular, in coaxial OAM interferometers, this dependence allows a change in optical phase to be measured from the rotation of a petal pattern~\cite{Jia2017,Zhu2022,Xie2025}.

When the interfering fields are generated by nonlinear wave mixing, their spatial phase can carry information about the incident beams. In resonant atomic media, four-wave mixing (FWM) has been used to transfer OAM and to identify nonlinear channels through the topological charges of their outputs~\cite{Walker2012,Akulshin2015,Offer2018,Offer2021}. In calculations by Verma and co-workers~\cite{Verma2022}, a generated Stokes field reproduces the intensity profile of a structured probe and acquires its conjugate spatial phase. This phase can be revealed by interfering the Stokes field with a copropagating plane wave. The spatial structure of the pump field also plays a role in FWM sources of quantum-correlated beams~\cite{Boyer2008}. Shaping its angular spectrum has been used to encode information in the spatial correlations between entangled twin beams~\cite{Nirala2023}.

For a phase shift applied uniformly across an incident beam, the intensity profile and topological charge both remain unchanged. To detect whether this shift is transferred, one can interfere the generated field with a phase reference. In cold cesium, de Aquino Carvalho and co-workers observed coherent phase transfer in forward FWM by scanning the phase of one component of a two-mode probe. Each detector recorded temporal fringes from the interference of a transmitted probe component with the FWM field generated from the other component~\cite{Carvalho2025}.

In this work, we use a degenerate forward-FWM geometry in which two signals are generated simultaneously in distinct phase-matched directions. Previous studies in this geometry examined the spatial profile of each signal separately using Gaussian, LG, and OAM Poincar\'e-sphere pump modes~\cite{Motta2022,Motta2023,Motta2024}. In the Poincar\'e-sphere experiment, varying the relative phase of the constituent modes also changed the pump intensity profile~\cite{Motta2024}. Here we probe the relative phase of the two generated signals by bringing them onto a common axis, so that each serves as the phase reference for the other. We apply a spatially uniform phase shift to one pump while keeping its intensity profile fixed. Because this shift enters the two nonlinear polarizations differently, it rotates the interference pattern of the generated fields.

To test the phase readout, we follow the rotation in two configurations. With the output optical paths matched, we observe a three-petal pattern with nearly straight crests. With unequal output paths, the six-petal pattern has crests that curve with radius. By comparing angular intensity profiles at the same radius in successive images, we can read the phase change in both cases. The third-order polarization gives the phase transferred to each field, and a paraxial LG model describes how propagation shapes the pattern recorded by the camera.

\begin{figure}[!tbp]
\centering
\includegraphics[width=\columnwidth]{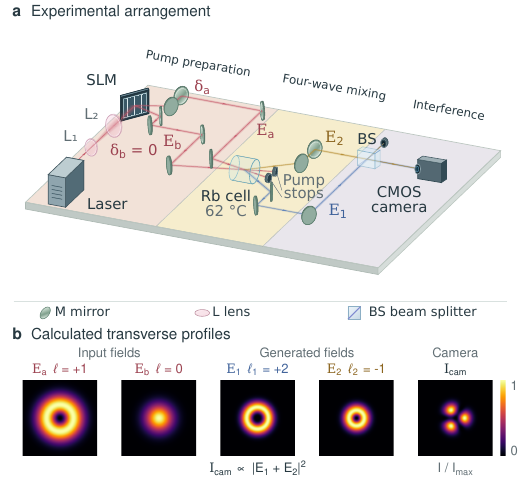}
\caption{Experimental setup and calculated transverse profiles. (a) A single laser supplies the SLM-prepared pump beams, which have parallel linear polarizations and cross in the Rb cell. Reference measurements with Gaussian beams gave entrance powers of approximately $0.30$~mW for each pump beam and $1/e^2$ intensity diameters of $0.67$~mm at the cell center. Transmitted pump beams are blocked, and mirrors direct the generated fields to a beam splitter for coaxial detection on the CMOS camera. (b) Calculated intensities of the input beams (charges $(1,0)$) and the generated fields (charges $(2,-1)$), together with the three-petal interference pattern of the generated fields at zero applied phase and matched propagation. Each profile is normalized to its own maximum.}
\label{fig:setup}
\end{figure}

\section{Experimental arrangement}
\label{sec:experiment}
We present in figure~\ref{fig:setup}(a) the experimental setup for the degenerate forward-FWM geometry and the interferometer that brings the two generated fields onto a common axis after the rubidium cell. A tunable diode laser (Toptica DL pro), locked to the $^{85}$Rb D$_2$ crossover from $F_g=3$ to $F_e=3,4$, supplies two mutually coherent pump fields, $E_a$ and $E_b$, with wave vectors $\bm k_a$ and $\bm k_b$. We denote their spatially uniform phases by $\delta_a$ and $\delta_b$, respectively. A Hamamatsu liquid-crystal-on-silicon spatial light modulator (SLM) prepares the transverse mode of each beam and allows us to vary $\delta_a$ while holding $\delta_b$ fixed.

\begin{figure}[!tbp]
\centering
\includegraphics[width=\columnwidth]{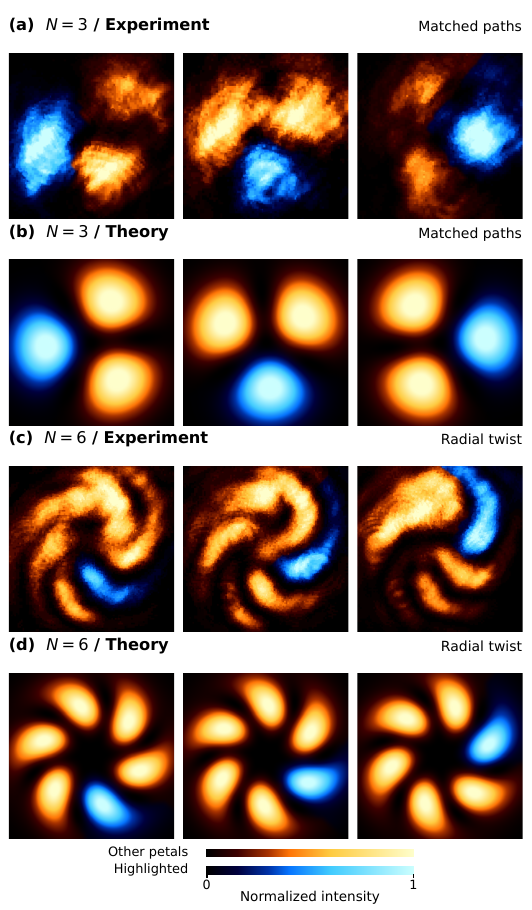}
\caption{Interference of the generated fields during a pump-phase scan. Rows (a,b) show three petals with matched paths and (c,d) show six with unequal paths. The programmed phase advances by $90^\circ$ between successive images shown in each experimental row. The calculations in (b,d) use an input beam waist $w_0=0.75$~mm, wavelength $\lambda=780$~nm, and equal detected powers in the two channels. For comparison with the camera images, we display the calculated frames in the observed direction of rotation. In each sequence, we align the first calculated pattern with the first experimental image and apply that same angular offset to all subsequent calculated frames. Blue--cyan highlights one petal. Both color maps encode the same normalized intensity within each image.}
\label{fig:exp-images}
\end{figure}

\begin{figure*}[!tp]
\centering
\includegraphics[width=0.92\textwidth]{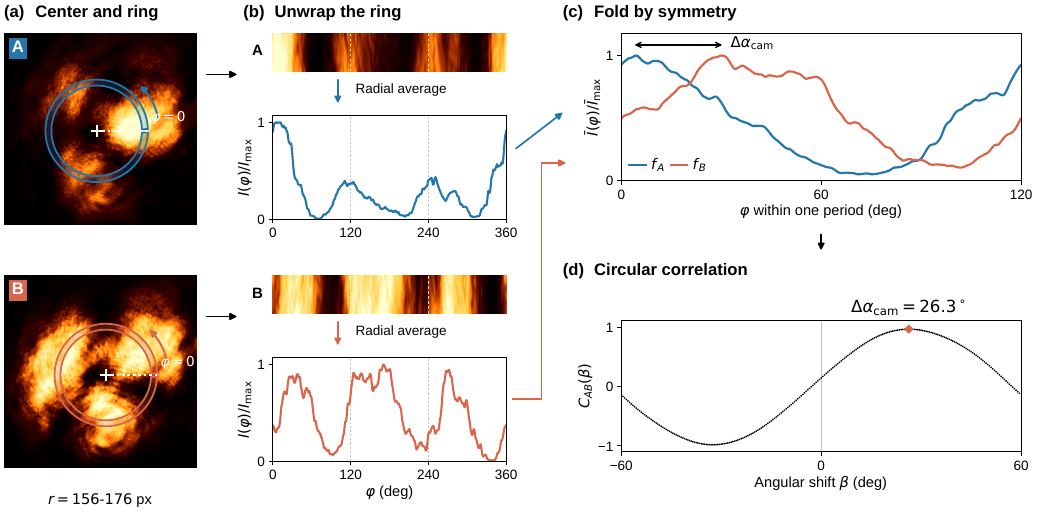}
\caption{Rotation of a three-petal pattern between consecutive images A and B. (a) The two circles mark the inner and outer edges of the selected ring, at radii of 156 and 176 pixels from the symmetry center of each image. After Gaussian smoothing ($\sigma=0.8$ pixel), we score the candidate rings by the variance of the sector-averaged angular intensity relative to the mean intensity within the ring. (b) Averaging the intensity across the width of the selected ring at each angle gives a profile around the full circumference. (c) Angular profiles for images A and B after averaging over the three $120^\circ$ sectors. Each curve is shown normalized to its own maximum. (d) Circular cross-correlation calculated from the profiles in (c) after mean subtraction and rescaling. The position of the peak gives the angular displacement $\Delta\alpha_{\mathrm{cam}}$ between images A and B.} 
\label{fig:workflow}
\end{figure*}

To change the phase of one of the input fields, we shift the carrier of the phase-only hologram for beam $a$, keeping the modulation depth and hence the diffraction efficiency fixed~\cite{Davis1999}. In an isolated diffraction order $m$, a programmed carrier shift $\delta_{\mathrm{SLM}}$ ideally adds a uniform optical phase $m\delta_{\mathrm{SLM}}$. We use $\delta=\delta_a-\delta_{a,0}$ for the optical phase increment at the cell relative to the start of the scan. 

The input fields have parallel linear polarizations and intersect at approximately $6$~mrad in a magnetically shielded, $5$-cm cell containing natural-abundance rubidium vapor at $62\,{}^\circ$C. The generated fields $E_1$ and $E_2$ propagate along the directions $2\bm k_a-\bm k_b$ and $2\bm k_b-\bm k_a$, respectively. We measure the topological charge of each signal separately with the tilted-convex-lens technique~\cite{Vaity2013}.

\begin{figure}[!tbp]
\centering
\includegraphics[width=\columnwidth]{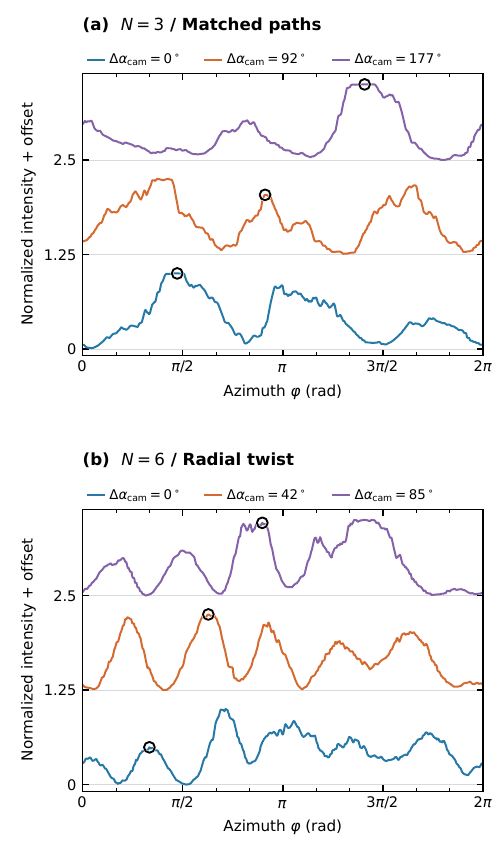}
\caption{Angular intensity profiles from the selected ring for the camera images in Fig.~\ref{fig:exp-images}(a,c). Each panel spans the full circumference, with azimuth increasing counterclockwise from a common origin within that panel. The curves are normalized to their individual maxima and offset vertically for clarity. Open circles mark the highlighted petal, and $\Delta\alpha_{\mathrm{cam}}$ gives the rotation accumulated over the accepted consecutive pairs between displayed images. For the sector-averaged six-petal profiles in (b), the fringe contrast $(I_{\max}-I_{\min})/(I_{\max}+I_{\min})$ reaches 0.64 in the measurements and about 0.95 in the calculation.}
\label{fig:exp-profiles}
\end{figure}

\begin{figure}[!tbp]
\centering
\includegraphics[width=\columnwidth]{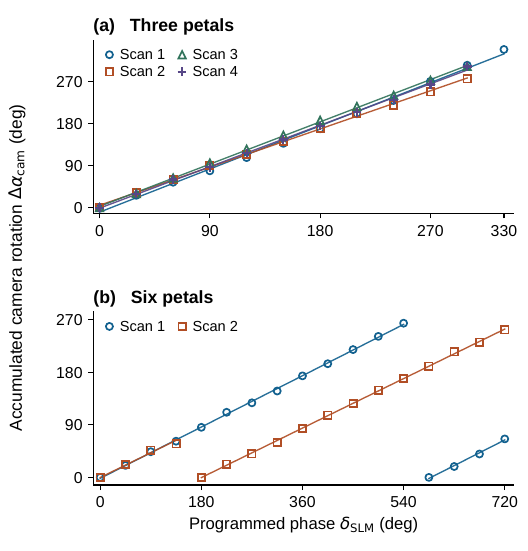}
\caption{Accumulated counterclockwise camera rotation versus programmed phase for (a) three and (b) six petals. Symbols distinguish the four scans in $30^\circ$ steps in (a) and the two scans in $45^\circ$ steps in (b). Within each uninterrupted segment the first frame defines zero rotation. Each scan is fitted with a common slope and a separate intercept for each segment.}
\label{fig:rotation-scans}
\end{figure}

We investigate two combinations of input modes. For a charge-one vortex and a Gaussian beam, $(\ell_a,\ell_b)=(1,0)$, we measure output charges $(\ell_1,\ell_2)=(2,-1)$. Opposite input charges $(1,-1)$ give the output pair $(3,-3)$. To observe the two signals together, we block the transmitted pump beams and use steering optics to superimpose the generated fields coaxially at a beam splitter. A CMOS camera (Thorlabs CS165MU/M) records the resulting interference pattern. We match the two output paths for the three-petal pattern shown in Fig.~\ref{fig:setup}(b) and introduce a path difference of approximately $70$~cm for the six-petal measurement.

During a scan the camera records the pattern as the SLM steps the phase of beam $a$. The two devices operate asynchronously, so we inspect the recordings and exclude frames visibly acquired during a hologram transition.

\section{Phase readout in the generated fields}
\label{sec:results}

As we scan the phase of input beam $a$, the three petals in Fig.~\ref{fig:exp-images}(a) turn around their common center. The six petals in row~(c) also rotate, but their crests are curved in a spiral-like shape due to the difference in optical path for this particular set of parameters. The calculated patterns for matched and unequal paths in rows~(b) and (d) reproduce this difference in shape (Sec.~\ref{sec:model}). A curved crest crosses different azimuths at different radii, so we measure its rotation by comparing successive images within the same ring. We use this procedure for both patterns.

\subsection{Rotation from angular intensity profiles}
\label{sec:measurement}

To analyze the interferograms, we first treat the images by performing background subtraction, intensity normalization, and a Gaussian smoothing. Then, we determine each image's center independently by maximizing its $N$-fold rotational symmetry, where $N$ is the number of petals. Around each image center, we compare concentric rings of equal width by the strength of the angular modulation common to all petals [Fig.~\ref{fig:workflow}(a)]. We select the ring with the highest median score over the images and use its inner and outer radii throughout the data set.

To obtain the angular profile of each image, we average the intensity across the width of the selected ring at each angle [Fig.~\ref{fig:workflow}(b)]. Since the pattern has $N$ petals, averaging the $N$ sectors of angular width $P=2\pi/N$ brings the repeated features into profile [Fig.~\ref{fig:workflow}(c)]. We then subtract the mean of each folded profile and re-scale it. For the resulting profiles $f_A$ and $f_B$ of two consecutive images, the circular cross-correlation is~\cite{Xie2025}
\begin{equation}
 C_{AB}(\beta)=\sum_j f_A(\varphi_j)f_B(\varphi_j+\beta).
 \label{eq:correlation}
\end{equation}
Its peak gives the angular shift that best aligns the two profiles, positive for counterclockwise motion on the camera. For the two profiles shown in Fig.~\ref{fig:workflow}(c), we evaluate the correlation at 240 equally spaced angular shifts over one petal period. Figure~\ref{fig:workflow}(d) shows the resulting values at intervals of $0.5^\circ$. For these two particular images, the highest sample lies at $26.5^\circ$. Parabolic interpolation through this sample and its two neighbors gives a rotation of $26.3^\circ$. 

The main source of error in this procedure is the choice of image centers, which set the angular coordinates of the pixels. We typically allow a tolerance of 5 pixels per center, which gives a geometric angular scale of $2\arcsin(5/166)\simeq3.5^\circ$ for the pair. To test how sensitive the peak is to centering, we repeated the extraction using the center and several offsets of 5 pixels spaced equally in direction, independently for each image. For this pair, the largest change in the extracted rotation was approximately $2^\circ$. 

To follow a full scan, we must account for the fact that each pair of folded profiles gives the rotation only modulo the petal spacing $P$. To track a petal across frames, we therefore assume that each interframe rotation has magnitude below $P/2$ ($60^\circ$ for three petals and $30^\circ$ for six). We retain pairs with a strong isolated correlation peak away from this boundary and sum their signed shifts within each uninterrupted sequence. In this sense, the accumulated rotations in Fig.~\ref{fig:exp-profiles} reach $177^\circ$ for three petals and $85^\circ$ for six.

\begin{samepage}
Having tracked the rotation through each uninterrupted sequence, we can now compare it with the phase programmed on the SLM (Fig.~\ref{fig:rotation-scans}). For three petals, the mean slope magnitude is $0.98\pm0.03$ degrees of camera rotation per degree of programmed phase. For six petals, it falls to $0.48\pm0.01$. The uncertainties are standard errors of the mean across scans. We use the magnitudes because the sense of rotation on the camera depends on the diffraction order and image parity.\par
\end{samepage}

\section{Phase transfer and propagation}
\label{sec:model}
For the same programmed phase step, the three-petal pattern rotates about twice as far as the six-petal pattern. To see how the pump phases and topological charges give rise to this difference, we write the third-order polarizations in the two phase-matched directions of Fig.~\ref{fig:setup}(a) as
\begin{equation}
P_1\propto\chi_1 E_a^2E_b^*,\qquad P_2\propto\chi_2 E_b^2E_a^*.
\label{eq:local-fwm}
\end{equation}
Here $\chi_1$ and $\chi_2$ are the effective nonlinear susceptibilities. Writing each pump field as $E_j=\mathcal U_j(r,\varphi)e^{\ii\delta_j}$, with $j=a,b$ and helical factor $e^{\ii\ell_j\varphi}$ in $\mathcal U_j$, we obtain output charges $\ell_1=2\ell_a-\ell_b$ and $\ell_2=2\ell_b-\ell_a$, with uniform phases $\theta_1=2\delta_a-\delta_b$ and $\theta_2=2\delta_b-\delta_a$. The input fields contribute $\theta_1-\theta_2=3(\delta_a-\delta_b)$ to the relative phase, and the susceptibilities add a fixed offset for a stable atomic response. Increasing $\delta_a$ by $\delta$ advances the phase of the first polarization by $2\delta$ and retards the phase of the second by $\delta$. For fixed output paths the same increments appear in the fields at the camera,
\begin{equation}
 E_1(\mathbf r;\delta)=e^{2\ii\delta}E_1(\mathbf r;0),\qquad
 E_2(\mathbf r;\delta)=e^{-\ii\delta}E_2(\mathbf r;0).
 \label{eq:factorization}
\end{equation}
Equation~\eqref{eq:factorization} also holds when the source extends over a finite length. Because the imposed phase increment is uniform across the interaction region, the same factor multiplies every contribution to a given output, provided the transverse profiles of the input fields and the effective susceptibilities are independent of $\delta$.

When the two fields are superimposed at the camera, their relative phase enters the interference term as
\begin{equation}
I_{\mathrm{cross}}(r,\varphi)\propto
V(r)\cos\!\left[q\varphi+3\delta+\Phi(r)\right],
\label{eq:interference}
\end{equation}
where $q=\ell_1-\ell_2=3(\ell_a-\ell_b)$ is the signed charge difference. Here $V(r)$ is the amplitude of the intensity modulation, and $\Phi(r)$ includes propagation and fixed phase offsets. On a circle about the beam axis, the cosine has $N=|q|$ maxima. Let $\alpha$ be the azimuthal position of a given bright petal at a fixed radius. As the pump phase changes, the argument of the cosine at this maximum stays at the same multiple of $2\pi$. This gives
\begin{equation}
\frac{\dd\alpha}{\dd\delta}=-\frac{3}{q}=-\frac{1}{\ell_a-\ell_b},\qquad
\left|\frac{\dd\alpha}{\dd\delta}\right|=\frac{3}{N}.
\label{eq:rotation-law}
\end{equation}
Equation~\eqref{eq:rotation-law} predicts one degree of rotation per degree of optical pump phase for three petals and half a degree for six. In the azimuthal convention used here, the corresponding slopes are $-1$ and $-1/2$. For an ideal first diffraction order, a programmed phase step produces an optical phase step of the same magnitude. The predicted slope magnitudes can therefore be compared directly with the measured values of $0.98\pm0.03$ and $0.48\pm0.01$ in Fig.~\ref{fig:rotation-scans}.

We can also use the measured rotation to recover the change in relative phase between the generated fields. At a fixed radius, a rotation by one petal spacing corresponds to a full $360^\circ$ cycle of relative phase, as expressed by $\Delta\theta_{12}=-q\Delta\alpha$ modulo $2\pi$. In the three-petal pattern, adjacent maxima are $120^\circ$ apart. The $26.3^\circ$ rotation measured in Fig.~\ref{fig:workflow}(d) therefore gives a relative phase change of $360^\circ\times(26.3^\circ/120^\circ)=78.9^\circ$ in magnitude. To infer the phase step on the pump, we then use the response of the two mixing channels. One output advances by $2\delta$ while the other is retarded by $\delta$, so their relative phase changes by $3\delta$. The inferred pump-phase step is thus $78.9^\circ/3=26.3^\circ$ in magnitude on the branch tracked between frames. A further $120^\circ$ shift of the pump phase would add a full cycle to the relative output phase and reproduce the same fringe orientation.

The rotation law gives the displacement of a crest at a fixed radius. To account for the curved crests in Fig.~\ref{fig:exp-images}(c), we now examine how propagation contributes to the radial phase $\Phi(r)$ in Eq.~\eqref{eq:interference}. In the thin-medium approximation, we represent the nonlinear source at a common transverse plane. We model the two experimental input charge pairs, $(\ell_a,\ell_b)=(1,0)$ and $(1,-1)$, using LG pump modes with radial index $p=0$ and equal waists $w_0$ at their intersection. For these input modes, each third-order polarization in Eq.~\eqref{eq:local-fwm}, proportional to $E_a^2E_b^*$ or $E_b^2E_a^*$, has a radial envelope of the form $r^{|\ell_j|}\exp(-3r^2/w_0^2)$, where $\ell_j$ is the charge of the corresponding output. This is the radial profile of a single $p=0$ LG mode with waist $w_s=w_0/\sqrt{3}$. The field generated in channel $j=1,2$ after propagation over a distance $z_j$ is then
\begin{equation}
E_j(r,\varphi,z_j)=A_j e^{\ii\theta_j}
u_{\ell_j,0}(r,\varphi,z_j;w_s).
\label{eq:projection}
\end{equation}
Here $u_{\ell,p}$ is a normalized LG mode of topological charge $\ell$ and radial order $p$. The complex amplitude $A_j$ sets the strength and fixed phase of the generated field in channel $j$, while $\theta_j$ carries the dependence on the uniform pump phases.

For these two modes the propagation-dependent phase in Eq.~\eqref{eq:interference}, together with its constant offset, is
\begin{equation}
\begin{aligned}
\Phi(r)={}&-\frac{kr^2}{2}\left(\frac{1}{R_1}-\frac{1}{R_2}\right)\\
&+(|\ell_1|+1)\zeta_1-(|\ell_2|+1)\zeta_2+\Phi_0,
\end{aligned}
\label{eq:propagation-phase}
\end{equation}
where $k=2\pi/\lambda$, $R_j$ is the wavefront radius of curvature, $\zeta_j$ is the Gouy phase, and $\Phi_0$ collects fixed phase offsets. For equal propagation distances from the common waist the curvatures are also equal, so the crest lies at a single azimuth. Different wavefront curvatures produce a quadratic radial phase and hence twisted petals. The Gouy terms shift the overall orientation. At fixed pump phase, a crest followed outward from $r_1$ to $r_2$ then changes azimuth by
\begin{equation}
 \alpha(r_2)-\alpha(r_1)=\frac{k(r_2^2-r_1^2)}{2q}
 \left(\frac{1}{R_1}-\frac{1}{R_2}\right).
 \label{eq:radial-twist}
\end{equation}
In this model the radial twist in Eq.~\eqref{eq:radial-twist} arises from the unequal wavefront curvatures of the generated fields after the cell. With fixed propagation and phase-independent channel amplitudes, both $V(r)$ and $\Phi(r)$ remain unchanged during the phase scan. At each radius, the phase change between images then comes entirely from the $3\delta$ term in Eq.~\eqref{eq:interference}. A channel may also contain several radial orders of the same charge, whose superposition determines where the fringes are visible. For fixed mode weights, every component carries the uniform phase factor in Eq.~\eqref{eq:factorization} and the same rotation law applies.

For the matched-path calculation in Fig.~\ref{fig:exp-images}(b) we evaluate both fields at their source waists. To represent the unequal paths in row~(d), we evaluate $E_2$ at its waist and propagate $E_1$ by the experimental path difference. The input beam waist and propagation distances were specified independently of the rotation fits. The calculation gives straight crests in the first case and twisted ones in the second. In the experiment the input charges and the output path difference change together, so the comparison of fringe curvature across the two measured configurations is qualitative. Applying the same center search, circular correlation, and slope analysis to the calculated images recovers the magnitudes in Eq.~\eqref{eq:rotation-law}.

The experimental profiles in Fig.~\ref{fig:exp-profiles} have lower contrast than the calculated ones, particularly for the six curved petals. At the camera, the visibility depends on the overlap of the generated fields in transverse position and polarization. For equal waists, radial orders, and propagation distances, the $+3$ and $-3$ modes have identical radial intensities. Unequal paths change this overlap. Even in the matched-path images, however, the petals differ in brightness. Imperfections in the pump modes or spatial variations of the atomic response could modify the nonlinear source relative to the ideal single-plane calculation. Phase fluctuations during a camera exposure could further reduce the observed contrast.

\section{Discussion and conclusion}
We have shown that the interference of two fields generated simultaneously by degenerate four-wave mixing in rubidium vapor provides a direct way to read the relative phase they acquire from the pump beams. A uniform phase shift $\delta$ applied to one pump leaves its intensity profile unchanged, yet it enters the two nonlinear polarizations differently. The $E_a^2E_b^*$ channel advances by $2\delta$, while the $E_b^2E_a^*$ channel is retarded by $\delta$. By bringing these outputs onto a common axis, we make each field the phase reference for the other and convert their relative phase change of $3\delta$ into a measurable rotation of the interference pattern.

How far the pattern rotates depends on the number of petals, which is set by the difference in topological charge between the generated fields. Consider a $30^\circ$ optical phase step applied to one pump. The relative phase of the two outputs would change by $90^\circ$, moving each bright crest through one quarter of the angular spacing between adjacent petals. For three petals, that spacing is $120^\circ$, giving a rotation of $30^\circ$. For six petals, the spacing is $60^\circ$, so the same phase step would rotate the pattern by only $15^\circ$. This accounts for the factor of two between the slopes measured in the two configurations.

The six-petal measurement also shows why this readout works with curved fringes. Unequal wavefront curvatures introduce a relative phase that varies with radius and bends the petals. With stable output paths, this contribution is the same in consecutive images at a given radius and cancels when their angular profiles are compared. The measured rotation then gives the change in relative phase between the two FWM fields directly from the interferograms. This makes it possible to follow phase transfer through the nonlinear interaction using the generated light alone, even when the two outputs have propagated over different distances.

\section*{Funding} This work was supported by Funda\c{c}\~ao de Amparo \`a Pesquisa do Estado de S\~ao Paulo (FAPESP, Grant No.~2021/06535-0) and Coordena\c{c}\~ao de Aperfei\c{c}oamento de Pessoal de N\'ivel Superior (CAPES, PROEX Grant No.~534/2018, No.~23038.003382/2018-39). A.~A.~C. de Almeida acknowledges financial support from the Office of Naval Research (ONR, Grant No.~N62909-23-1-2014) and Petrobras (2025/00209-4). S.~S.~V. acknowledges financial support from CNPq (Grant No.~307722/2023-6). M.~P.~M. de Souza acknowledges support under SEI process No.~23118.006316/2024-79.
\section*{Disclosures} The authors declare no conflicts of interest.
\section*{Data availability} Data underlying the results presented in this paper are available from the corresponding author upon reasonable request.

\FloatBarrier
\bibliographystyle{elsarticle-num}
\bibliography{references}
\end{document}